%% file: main.tex
\pdfoutput=1
\documentclass[letterpaper,twocolumn,10pt]{article}
\usepackage{usenix2019_v3}
\usepackage{graphicx}
\usepackage{amsmath}
\usepackage{amssymb}
\usepackage{booktabs}
\usepackage{multirow}
\usepackage{subcaption}
\usepackage{xspace}
\usepackage{placeins}
\usepackage{enumitem}
\usepackage{xurl}   %

\graphicspath{{figures/}}

\makeatletter
\renewcommand\section{\@startsection{section}{1}{\z@}%
  {-2.2ex \@plus -.5ex \@minus -.2ex}{1.2ex \@plus .2ex}{\reset@font\large\bf}}
\renewcommand\subsection{\@startsection{subsection}{2}{\z@}%
  {-1.8ex \@plus -.5ex \@minus -.2ex}{.8ex \@plus .2ex}{\normalfont\large\bfseries}}
\renewcommand\subsubsection{\@startsection{subsubsection}{3}{\z@}%
  {-1.6ex \@plus -.5ex \@minus -.2ex}{.6ex \@plus .2ex}{\normalfont\normalsize\bfseries}}
\renewcommand\paragraph{\@startsection{paragraph}{4}{\z@}%
  {1.2ex \@plus .5ex \@minus .2ex}{-1em}{\normalfont\normalsize\bfseries}}
\makeatother
\makeatletter
\let\colreport@makecol\@makecol
\def\@makecol{%
  \setbox\z@\vbox{\unvcopy\@cclv}%
  \dimen@\@colroom \advance\dimen@-\ht\z@ \advance\dimen@-\dp\z@
  {\vbadness\@M \setbox\z@\vbox to\@colroom{\unvcopy\@cclv}%
   \typeout{COLGAP page \thepage\space col \if@firstcolumn 1\else 2\fi:
     \the\dimen@\space short, badness \the\badness}}%
  \colreport@makecol}
\makeatother
\setlist{topsep=3pt, partopsep=0pt, itemsep=2pt, parsep=0pt}

\newcommand{\sys}{\textsc{QHub}\xspace}

\definecolor{dkgreen}{rgb}{0,0.6,0}
\definecolor{gray}{rgb}{0.5,0.5,0.5}
\definecolor{mauve}{rgb}{0.58,0,0.82}
\definecolor{codegreen}{rgb}{0,0.6,0}
\definecolor{codegray}{rgb}{0.5,0.5,0.5}
\definecolor{codepurple}{rgb}{0.58,0,0.82}
\definecolor{backcolour}{rgb}{0.95,0.95,0.92}
\definecolor{light-gray}{gray}{0.95}
\definecolor{americanrose}{rgb}{1.0, 0.01, 0.24}
\definecolor{darkGreen}{RGB}{34, 139, 34}

\definecolor{checkpurple}{HTML}{7954A1}

\begin{document}

\date{}

\title{\Large \bf \sys: A Cost-Efficient  Model Hub for Quantized Models}

\author{
{\rm Haoran Ni$^{1}$, Yunjia Zheng$^{1}$, Tingfeng Lan$^{2}$, Zirui Wang$^{2}$,}\\
{\rm Zhaoyuan Su$^{3}$, Yue Cheng$^{2}$, Juncheng Yang$^{1}$}\\[4pt]
$^{1}$Harvard University \quad
$^{2}$University of Virginia \quad
$^{3}$Snowflake AI Research
} %

\maketitle

\begin{abstract}
\input{sections/abstract}
\end{abstract}

\input{sections/introduction}
\input{sections/background}
\input{sections/motivation}
\input{sections/design}
\FloatBarrier
\input{sections/evaluation}
\FloatBarrier
\input{sections/related}
\input{sections/conclusion}

\bibliographystyle{plain}
\bibliography{references}

\end{document}

%% file: sections/abstract.tex
Quantized models dominate storage on model hubs: they occupy 61\% of model bytes on the Hugging Face Hub, and GGUF accounts for 87\% of quantized bytes.
Repositories often publish multiple GGUF variants of the same weights to accommodate different hardware and deployment scenarios.
Although these variants are numerically related, differences in quantization grids and bit-packing layouts obscure cross-precision redundancy from chunk- and tensor-level deduplication.
Meanwhile, around 85\% of GGUF files are downloaded less than once a day, making on-demand reconstruction attractive.
However, requantizing from full-precision weights is too slow on the download path.

We present \sys, which exploits cross-precision redundancy by storing one shared quantized base variant and representing each remaining variant with its original scales and a compact residual.
The scales occupy only about 10\% of variant bytes, yet retaining them eliminates expensive scale search during reconstruction.
The residual corrects rounding differences introduced by the quantized base, enabling byte-exact reconstruction without full-precision weights.
\sys reconstructs cold variants on demand and caches those that are popular or expensive to reconstruct.
A trace-driven Hub-wide model estimates that \sys reduces monthly costs by 63\% for GGUF and 54\% across all quantized models, while cutting annual carbon emissions by 55\%, relative to storing every variant in full.
In a one-hour replay of Hub GGUF traffic on our cloud prototype, on-demand reconstruction sustains a median download throughput of 10\,Gbps.

%% file: sections/introduction.tex
\section{Introduction}
\label{sec:intro}

\begin{figure}[t]
  \centering
  \begin{subfigure}[t]{0.5\columnwidth}\centering
    \includegraphics[width=\linewidth]{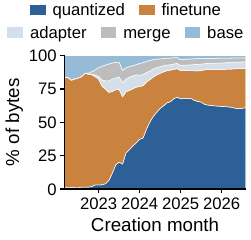}
    \caption{Hub model bytes}\label{fig:teaser-lineage}
  \end{subfigure}%
  \begin{subfigure}[t]{0.5\columnwidth}\centering
    \includegraphics[width=\linewidth]{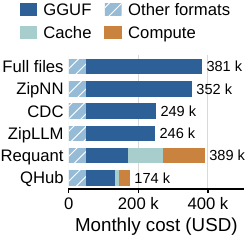}
    \caption{Monthly cost}\label{fig:teaser}
  \end{subfigure}
  \caption{ (a) Quantized models keep dominating Hub storage, accounting for 61.0\% of all model bytes. (b) \sys reduces the monthly cost of storing and delivering these models by 54\%, while reducing their storage footprint by 64\%, from 20.5 to 7.3 PB. Requant means requantization from full-precision on download, and CDC is chunk deduplication. All methods store non-GGUF formats in full.}
  \label{fig:first}
\end{figure}

Model hubs have become central to distributing open-weight models. On the
Hugging Face Hub, quantized models occupy 61.0\% of
public model bytes (Figure~\ref{fig:teaser-lineage}). Within that, GGUF accounts for 87\% of
those quantized bytes, or 17.8\,PB.
 A single model often appears in many GGUF
quantization schemes to fit different devices. These \emph{quantized variants}
multiply storage despite deriving from the same weights.

\begin{figure}[t]
  \centering
  \begin{subfigure}[t]{0.5\columnwidth}\centering
    \includegraphics[width=\linewidth]{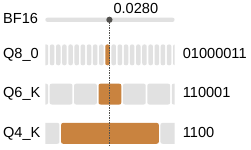}
    \caption{Quantization grids}\label{fig:dedup-grids}
  \end{subfigure}%
  \begin{subfigure}[t]{0.5\columnwidth}\centering
    \includegraphics[width=\linewidth]{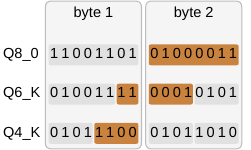}
    \caption{Packed bytes}\label{fig:dedup-bytes}
  \end{subfigure}
  \caption{Cross-precision variants resist deduplication. Different schemes
  map the same weight to different codes and pack them across different byte
  boundaries.}
  \label{fig:dedup}
\end{figure}

Conventional compression and deduplication recover little of this redundancy.
Each quantization scheme uses a different grid or codebook and packs codes
at different bit widths. Figure~\ref{fig:dedup} traces the resulting changes
in codes and byte boundaries. Even model-aware compressors
such as ZipNN~\cite{hershcovitch2025zipnn} and tensor-level deduplication such
as ZipLLM~\cite{wang2026zipllm} retain most variant bytes. Yet most files are
rarely read. The demand analysis in \S\ref{sec:motivation:demand} finds that
around 85\% of GGUF files receive less than one download per day. Reconstructing cold variants on demand could
save storage, provided downloads remain fast and reproduce uploaded files
byte for byte.

But simply requantizing from the original, full-precision weights also cannot meet those requirements. Quantization
repeats an expensive search on the download path, making high-throughput delivery impractical. Moreover, 37\% of GGUF bytes lack a matching source on the
Hub. Some variants also depend on calibration data that uploaders do not
provide. 

The key observation is that
\emph{scale search is expensive, but its results are small}: it takes
more than 90\% of quantization time, while the chosen scales occupy about 10\%
of variant bytes. Keeping those scales avoids repeating the search.

Based on this observation, we present \sys, a storage and delivery system for quantized models. Rather than requiring full-precision sources, \sys stores one quantized base variant per model group alongside each derived variant's original scales and a compact rounding residual. Together, these enable fast, byte-for-byte reconstruction without repeating scale search. Caches absorb popular downloads and reuse cached bases across variants; on a miss, \sys reconstructs the variant on demand and streams it to the client.

In summary, our paper makes three contributions:
{\setlength{\leftmargini}{1.2em}
\begin{itemize}\setlength{\itemsep}{2pt}\setlength{\parskip}{0pt}\setlength{\parsep}{0pt}
\item \textbf{Hub-wide study of quantized-model redundancy.}
To the best of our knowledge, we present the first Hub-wide characterization of cross-precision redundancy across quantized models. Across 17.8\,PB of GGUF files, we show why compression, deduplication, archival tiering, and full-precision requantization fall short. We also uncover the cold demand skew and scale-search asymmetry that make on-demand reconstruction practical.

\item \textbf{Compact, fast, and byte-exact delta encoding.}
We design a cross-precision delta representation for GGUF variants derived from the same weights, without requiring full-precision sources. \sys pairs one shared quantized base variant with each variant's retained scales and a compact residual. The storage of derived variant bytes is reduced to 13.2\%. Our encoding also makes reconstruction 63$\times$ faster than requantization by skipping scale search,  while reproducing every file byte for byte.

\item \textbf{Cloud prototype and Hub-wide evaluation.}
We build a cloud prototype of \sys that combines parallel chunk streaming with two-level caching. On a 9.6\,TB benchmark corpus, \sys cuts storage by 76\%, while on-demand downloads sustain a median of 10\,Gbps. Across the Hub, a validated model estimates that \sys shrinks quantized-model storage by 64\% and cuts monthly cost by 63\% for GGUF and 54\% overall. Figure~\ref{fig:teaser} compares the monthly costs. The model also estimates a 55\% reduction in annual carbon emissions across all quantized models.
\end{itemize}}

%% file: sections/background.tex
\section{Background}
\label{sec:background}

\subsection{Model Hub Publishing and Delivery}
\label{sec:background:weight-quantization}

Model hubs such as the Hugging Face Hub, or \emph{the Hub}, organize models
into \emph{repositories}. Each repository holds weight files and a model card
that can declare a parent model via \texttt{base\_model}. Pretrained and
fine-tuned source weights typically appear as BF16 or FP16 safetensors.

Publishers quantize these weights into several formats for different hardware.
Server formats such as FP8, NVFP4, GPTQ~\cite{gptq}, AWQ~\cite{awq}, and
bitsandbytes target datacenter GPUs. Local formats such as MLX and GGUF target
consumer devices with diverse memory budgets. Because GGUF holds 87\% of
quantized Hub bytes, as \S\ref{sec:motivation:footprint} shows, we focus on
GGUF below and store other formats in full.

In the \texttt{llama.cpp} workflow, a publisher converts source weights to a
high-precision GGUF file and derives lower-bit GGUF files from
it~\cite{llama-quant-tool}. We call each GGUF file a \emph{quantized variant},
or simply a \emph{variant}. Community quantizers often upload only derived
variants, without source weights.

Because the Hub hosts and stores user-uploaded models, it must not alter user
content. Every download must return the exact file bytes that the publisher
uploaded. The Hub stores file contents by hash, so identical uploads already
share storage~\cite{hf-xet-download}. Clients can fetch whole files or HTTP
byte ranges and verify SHA-256 digests.

\subsection{GGUF Layout and Quantization}
\label{sec:background:quantization}

\begin{figure}[t]
  \centering
  \includegraphics[width=\columnwidth]{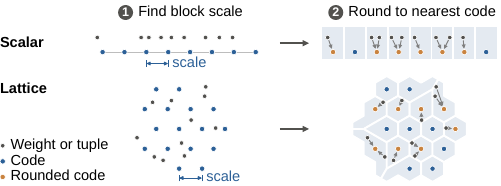}
  \caption{A scale sets the representable values. Scalar schemes choose one
  code per weight. Lattice schemes choose one codebook entry per weight
  tuple, drawn here in 2-D.}
  \label{fig:quant-unified}
\end{figure}

A GGUF variant begins with key--value metadata and tensor descriptors that
record each tensor's shape, scheme, and byte offset~\cite{gguf-spec}. Aligned
tensor data follows in the file body. One variant often mixes schemes across
tensors. For instance, Q4\_K\_M keeps normalization tensors unquantized,
stores sensitive projections at higher precision, and quantizes other
matrices at 4 bits. This file-level mix is its \emph{quantization recipe}.

Post-training quantization divides each quantized tensor into fixed-size
\emph{weight blocks} of 32 to 256 weights without retraining. Each block
stores packed low-bit \emph{codes} alongside parameters that set its
representable values. These parameters include scale factors and optional
offsets. We call both \emph{scales}. Packing scales and codes cuts storage
and memory traffic, with small rounding error.

GGUF schemes fall into two families, shown in
Figure~\ref{fig:quant-unified}~\cite{llama-quant}. \emph{Scalar schemes}
assign one code per weight to pick a \emph{level} on a 1-D grid. Legacy
schemes such as Q8\_0 and Q4\_1 use uniform levels in 32-weight blocks.
K-quants from Q2\_K to Q6\_K group 256 weights into a super-block with
quantized sub-block scales. \emph{Lattice schemes} from IQ1 to IQ3 instead encode 4-
or 8-weight tuples jointly using entries from a sparse vector codebook.
Changing the scheme alters the grid or codebook and shifts packed bit
boundaries.

\begin{figure}[t]
  \centering
  \begin{subfigure}[t]{0.5\columnwidth}\centering
    \includegraphics[width=\linewidth]{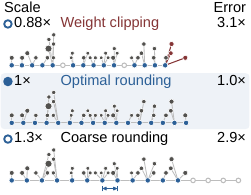}
    \caption{Rounding at candidate scales}\label{fig:scale-search-grids}
  \end{subfigure}%
  \begin{subfigure}[t]{0.5\columnwidth}\centering
    \includegraphics[width=\linewidth]{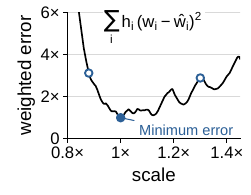}
    \caption{Searching for minimum error}\label{fig:scale-search-error}
  \end{subfigure}
  \caption{Scale search balances clipping against coarse spacing.
  Dot area shows each weight's importance $h_i$.}
  \label{fig:scale-search}
\end{figure}

Quantizing a block first chooses its scale and then rounds weights to their
nearest codes, as shown in Figure~\ref{fig:quant-unified}. Q8\_0 sets each
scale directly from the block's largest weight magnitude~\cite{ggml-quants}.
Most lower-bit schemes instead perform a \emph{scale search} over candidate
scales to reduce rounding error. In Figure~\ref{fig:scale-search-grids},
small scales clip large weights, while large scales space levels coarsely.

Typically, \texttt{llama.cpp} scores candidate scales by weighted squared
error $\sum_i h_i (w_i-\hat{w}_i)^2$ between original weights $w_i$ and
quantized values $\hat{w}_i$. Unweighted quantization sets $h_i=1$. An
optional importance matrix, or \emph{imatrix}, derives $h_i$ from calibration
data that uploaders rarely provide~\cite{llama-quant-tool}. Because weights
jump across rounding boundaries as the scale varies, the error curve in
Figure~\ref{fig:scale-search-error} is jagged and requires iterative search.
Lattice schemes also evaluate codebook entries across candidate scales. Once
scales are fixed, each block rounds weights or tuples to nearest codes.

%% file: sections/motivation.tex
\section{Motivation}
\label{sec:motivation}

\subsection{GGUF Variants Multiply Storage}
\label{sec:motivation:footprint}
\label{sec:motivation:alternatives}

\begin{figure}[t]
  \centering
  \includegraphics[width=\columnwidth]{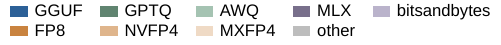}\par
  \begin{subfigure}[t]{0.5\columnwidth}\centering
    \includegraphics[width=\linewidth]{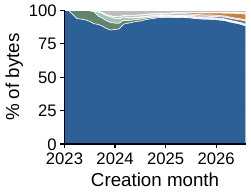}
    \caption{Stored bytes}\label{fig:hub-quant-bytes}
  \end{subfigure}%
  \begin{subfigure}[t]{0.5\columnwidth}\centering
    \includegraphics[width=\linewidth]{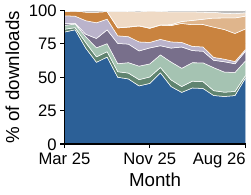}
    \caption{Monthly downloads}\label{fig:hub-quant-downloads}
  \end{subfigure}
  \caption{GGUF dominates quantized models on the Hub, holding 87\% of
  quantized bytes and serving the largest share of downloads.}
  \label{fig:hub-quant}
\end{figure}

Quantized repositories make up only 17.9\% of Hub model repositories.
The Hub snapshot in Figure~\ref{fig:teaser-lineage} puts them at 61.0\% of
model bytes. Among quantized formats, GGUF leads in both stored bytes and
downloads; Figure~\ref{fig:hub-quant} compares the formats. In August 2026, the
Hub held 17.8\,PB of GGUF data in 1.9\,M files across 200\,k repositories.

\begin{figure}[t]
  \centering
  \begin{subfigure}[t]{0.5\columnwidth}\centering
    \includegraphics[width=\linewidth]{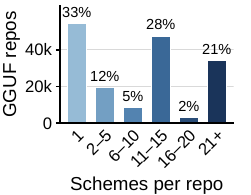}
    \caption{Repositories}\label{fig:hub-gguf-types-repos}
  \end{subfigure}%
  \begin{subfigure}[t]{0.5\columnwidth}\centering
    \includegraphics[width=\linewidth]{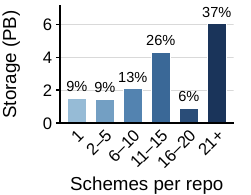}
    \caption{Stored bytes}\label{fig:hub-gguf-types}
  \end{subfigure}
  \caption{Repositories with multiple quantization schemes make up 67\% of
  GGUF repos and hold 91\% of GGUF bytes.}
  \label{fig:gguf-types}
\end{figure}

Server-oriented formats such as FP8, GPTQ, and AWQ typically publish
one bit width per repository. GGUF targets local devices with diverse
memory budgets. A single repository therefore often publishes a ladder
of quantization schemes for the same model. On the Hub, 51\% of GGUF
repositories publish at least 11 schemes and hold 69\% of GGUF bytes.
Repositories with 21 or more schemes hold 37\% alone.
Figure~\ref{fig:gguf-types} breaks down the full distribution by repository count and stored bytes.

\begin{figure}[t]
  \centering
  \includegraphics[width=\columnwidth]{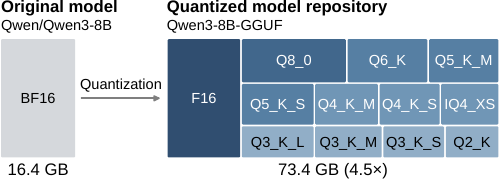}
  \caption{One BF16 source yields GGUF variants with different
  quantization schemes and storage costs.}
  \label{fig:gguf-derive}
\end{figure}

Figure~\ref{fig:gguf-derive} gives a concrete example. One 16.4\,GB
BF16 source yields 12 Qwen3-8B variants totaling 73.4\,GB, or
4.5$\times$ the source storage. Popular models are also quantized
independently across repositories, multiplying storage further.

\looseness=1
These variants represent nearly the same original weights, yet standard
compression and deduplication recover little of that redundancy. Packed
low-bit codes have high byte entropy, so lossless compressors such as
\texttt{zstd}~\cite{zstd} and ZipNN~\cite{hershcovitch2025zipnn} retain
about 99\% of GGUF bytes. Deduplication also struggles across schemes.
Different grids and codebooks change the codes, while different bit
widths shift byte boundaries. Figure~\ref{fig:dedup} illustrates both effects.
Chunk and tensor deduplication systems, including Xet~\cite{hf-xet-download} and
ZipLLM~\cite{wang2026zipllm}, retain more than half of the bytes.
\S\ref{sec:eval:cost} and \S\ref{sec:eval:codec} evaluate these
baselines.

\subsection{Cold Demand Favors On-Demand Reconstruction}
\label{sec:motivation:demand}

\begin{figure}[t]
  \centering
  \begin{subfigure}[t]{0.53\columnwidth}\centering
    \includegraphics[width=\linewidth]{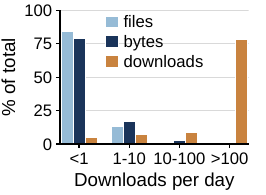}
    \caption{Across files}\label{fig:gguf-cold-files}
  \end{subfigure}%
  \begin{subfigure}[t]{0.47\columnwidth}\centering
    \includegraphics[width=\linewidth]{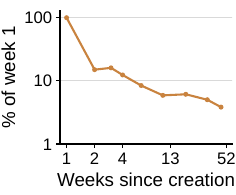}
    \caption{Over time}\label{fig:gguf-decay}
  \end{subfigure}
  \caption{Most GGUF bytes sit cold, and demand drops by an order of magnitude
  within weeks of release.
  (b) averages each repository's weekly downloads relative to its
  first week.}
  \label{fig:gguf-cold}
\end{figure}

\looseness=1
Demand for GGUF files is highly skewed. We analyze daily download
statistics across all public Hub repositories~\cite{hf-hub-stats}.
As Figure~\ref{fig:gguf-cold} shows, in August 2026, around 85\% of GGUF files
received less than one download per day, yet accounted for 79\% of GGUF
bytes. Demand also declines sharply within weeks of a repository’s
release, leaving the Hub paying to store a growing tail of rarely
accessed variants. While storage tiering reduces the cost of untouched
files, retrieval fees can offset savings even for infrequently accessed
variants (\S\ref{sec:eval:ablation}). This demand pattern favors storing
cold variants compactly, reconstructing them on demand, and caching
popular \mbox{variants}.

\subsection{Retaining Scales Avoids Expensive Requantization}
\label{sec:motivation:scales}

A direct way to reconstruct variants on demand is to store only the
full-precision source weights and requantize them on each download.
However, this approach faces obstacles on the Hub. Repeating
quantization on the download path is too slow. Delivering a single
download at 10\,Gbps requires about 100 cores for scalar schemes and
more than 700 cores for lattice schemes.  Slower downloads would delay inference startup.
Fetching and loading weights already dominates LLM cold-start
latency~\cite{fu2024serverlessllm,zhang2025blitzscale,lou2026hydraserve}.

\begin{figure}[t]
  \centering
  \includegraphics[width=\columnwidth]{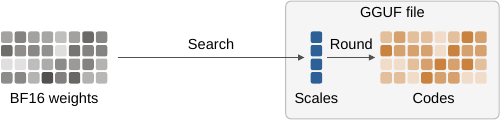}
  \caption{For the measured schemes, quantization searches for scales
  and then rounds weights to codes.}
  \label{fig:quant-steps}
\end{figure}

\begin{figure}[t]
  \centering
  \includegraphics[width=\columnwidth]{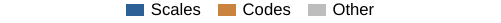}\par
  \begin{subfigure}[t]{0.5\columnwidth}\centering
    \includegraphics[width=\linewidth]{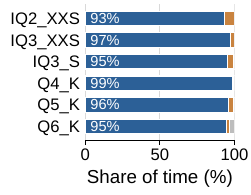}
    \caption{Quantization time}\label{fig:quant-time}
  \end{subfigure}%
  \begin{subfigure}[t]{0.5\columnwidth}\centering
    \includegraphics[width=\linewidth]{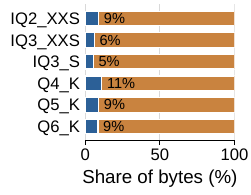}
    \caption{Storage}\label{fig:scale-bytes}
  \end{subfigure}
  \caption{Scale search takes 93--99\% of \texttt{llama.cpp} quantization
  time, yet the scales occupy only 5--11\% of file bytes.}
  \label{fig:scales}
\end{figure}

Profiling shows where quantization spends its time.
Figure~\ref{fig:quant-steps} separates scale search from rounding
weights to codes. Across the K-quant and lattice schemes we measure,
searching for scales and lattice entries takes 93--99\% of quantization
time. Figure~\ref{fig:scales} quantifies the asymmetry: the chosen scales
occupy only 5--11\% of variant bytes. Once scales are fixed, rounding is fast.
Retaining those scales also preserves the effect of any importance
matrix used during quantization.

\begin{figure}[t]
  \centering
  \includegraphics[width=\columnwidth]{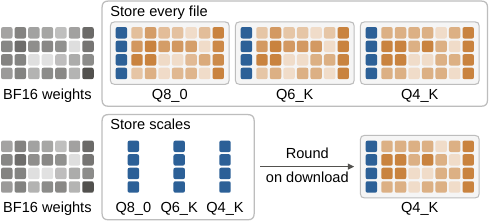}
  \caption{Retaining per-variant scales turns on-demand reconstruction into
  fast rounding.}
  \label{fig:keep-scales}
\end{figure}

This asymmetry suggests a simpler path, shown in
Figure~\ref{fig:keep-scales}. With full-precision source weights and retained
scales, a variant could be recovered on demand by fast rounding.

Turning this idea into a practical Hub system raises several challenges.
First, reconstruction must be byte-exact without relying on original source
weights, because those sources are often unavailable on the Hub. By contrast,
92\% of quantized GGUF bytes have a matching 8 or 6-bit variant.
Rounding from a quantized variant, however, can
introduce rounding errors. Besides, small floating-point differences across CPUs and
compilers can alter rounding decisions as well.

Second, on-demand reconstruction must sustain high throughput with low
first-byte latency and low memory usage. Buffering multi-GB variants or
tensors would delay the first byte and exhaust VM memory. 
Lattice schemes saturate one VM's cores first, while faster scalar
schemes hit per-VM network limits.

Third, the Hub must coordinate compute resources across concurrent
downloads. Quantization schemes vary in CPU cost. Cold misses
also often target related variants of the same model. Serving traffic at
line rate therefore requires balancing CPU and network load across VMs.
It also requires avoiding redundant reads and repeated reconstruction.

%% file: sections/design.tex
\section{Design}
\label{sec:design}

\subsection{Overview}
\label{sec:design:overview}

\begin{figure}[t]
  \centering
  \includegraphics[width=\columnwidth]{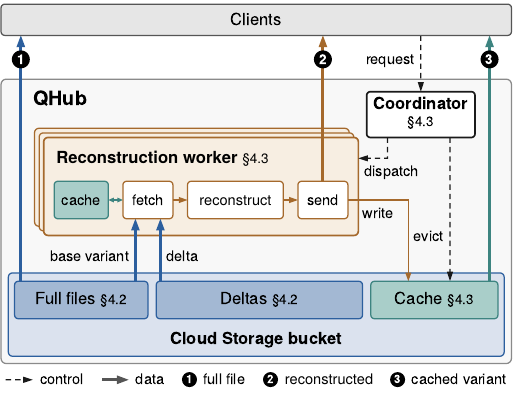}
  \caption{\sys overview. Full files and cached variants stream directly from
  object storage. Parallel VMs reconstruct uncached variants on the fly from a
  shared base and compact delta. The coordinator stays off the data path.}
  \label{fig:overview}
\end{figure}

\sys exploits redundancy across quantized variants to reduce storage costs while maintaining high-throughput delivery.
Figure~\ref{fig:overview} illustrates its design.
For each group of related variants, \sys stores one quantized \emph{base variant} in full and represents every other variant as a compact \emph{delta}.
Cold variants remain compact in storage and are reconstructed byte for byte on demand at line rate.

\paragraph{Compact Storage.}
\sys groups repositories that quantize the same weights. It stores
the highest-precision quantized variant as the shared base, in practice
Q8\_0 or Q6\_K. \sys generates a delta for each remaining variant. Each delta
keeps the variant's original block scales, eliminating read-path scale
search, and adds a compact \emph{residual} to correct rounding differences
introduced by using the quantized base in place of the original weights.
\sys partitions tensors by weight count into
self-contained \emph{weight chunks}. These chunks serve as a single unit for
bounded-memory reconstruction, range requests, cross-variant cache alignment,
and fault recovery.

\paragraph{On-Demand Delivery.}
On a download request, the coordinator 
routes the client along one of three read paths shown in Figure~\ref{fig:overview}.
Full files on path 1 and cached variants on path 3 stream directly
from object storage. Path 2 routes uncached variants to parallel
\emph{reconstruction VMs} that recover them on the fly from their base and
delta. Two-level caching absorbs popular
files in object storage and reuses base chunks across sibling variants in VM
memory, while chunked parallel streaming sustains 10\,Gbps on cold misses.

\subsection{Compact Storage}
\label{sec:design:compact}

\sys deduplicates identical files, groups related variants across
repositories around a shared base, and encodes derived variants in chunks
for independent, byte-exact reconstruction.

\subsubsection{Choosing a Shared Base Variant}
\label{sec:design:base-variants}

\begin{figure}[t]
  \centering
  \begin{subfigure}[t]{0.5\columnwidth}\centering
    \includegraphics[width=\linewidth]{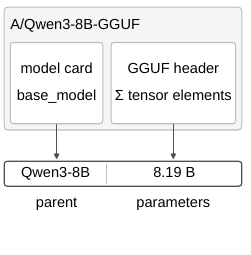}
    \caption{Group key}\label{fig:group-key}
  \end{subfigure}%
  \begin{subfigure}[t]{0.5\columnwidth}\centering
    \includegraphics[width=\linewidth]{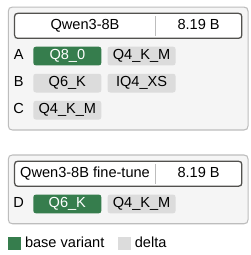}
    \caption{Groups and base variants}\label{fig:groups-base-variants}
  \end{subfigure}
  \caption{Grouping variants across repositories.}
  \label{fig:groups}
\end{figure}

Hub storage is content-addressed, so byte-identical uploads across repositories
already share one stored object. To capture redundancy across quantization
schemes, \sys groups repositories that quantize the same weights into a
\emph{variant group}.
Each group is keyed by two metadata fields: the parent model declared in the
repository card and the total parameter count in the GGUF header.
Figure~\ref{fig:group-key} identifies the two fields, and
Figure~\ref{fig:groups-base-variants} gives an example of grouping by declared parent. The declared parent separates
fine-tunes that share tensor shapes but differ in weights. The parameter count
separates vision projectors, draft models, and pruned derivatives that cite the
same parent. Repositories missing either field form singleton groups; 79.7\% of
Hub GGUF bytes carry a complete key.

Within each group, \sys stores the highest-precision quantized variant as the
shared base. In practice this is Q8\_0 or Q6\_K. Relative to full-precision source weights, which are
missing for 37\% of quantized bytes, it roughly halves storage and read I/O.
Relative to lower-bit schemes, it stays close enough to the original weights
that most target codes match, so residuals stay small.
When multiple files share that scheme, \sys picks the most downloaded
one so popular base requests need no reconstruction. Groups and base variants
can be refreshed periodically offline as the Hub evolves.

Model cards can be inaccurate: an unlabeled fine-tune may name its base model as its parent and retain the same parameter count. \sys therefore uses the group key only as an optimization hint. During encoding, \sys encodes each variant against its group base and retains the delta only if reconstruction is byte-exact and the delta meets a compactness threshold. Otherwise, \sys retries with the repository’s own Q8\_0 or Q6\_K base, or stores the variant in full if that also fails. Incorrect metadata can thus increase storage costs but never compromise reconstruction correctness. 

\subsubsection{Delta Representation}
\label{sec:design:residuals}

Each derived variant is stored as a compact delta paired with a reference to
its base variant. The GGUF header, unquantized tensors such as layer norms, and
nonzero padding are copied directly into the delta. For every quantized tensor
with a compatible base tensor, the delta stores two components: \emph{retained
scales} and a \emph{residual}. 

Storing scales is straightforward: \sys keeps
the target tensor's original scale bytes in full. Retaining them reconstructs
the exact quantization grid or scaled codebook, preserves
any importance-matrix calibration, and avoids read-path scale search.

The residual corrects rounding differences. When model weights are quantized, the quantizer rounded
the original full-precision weights under the chosen scales. But now during
reconstruction, the worker rounds the base variant weights under those same
scales instead. Because the base variant is itself quantized, these two
roundings occasionally yield different target codes. A straightforward residual
would record the difference between the two rounding results directly, either
for every weight or as positioned patches at mismatched indices. However, most
codes already match, making indices costly for sparse mismatches.

\begin{figure}[t]
  \centering
  \includegraphics[width=\columnwidth]{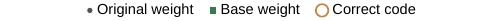}\par
  \begin{subfigure}[t]{0.5\columnwidth}\centering
    \includegraphics[width=\linewidth]{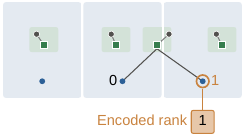}
    \caption{Scalar (Q4\_K)}\label{fig:codec-scalar}
  \end{subfigure}%
  \begin{subfigure}[t]{0.5\columnwidth}\centering
    \includegraphics[width=\linewidth]{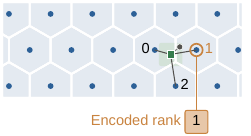}
    \caption{Lattice (IQ2\_XXS)}\label{fig:codec-lattice}
  \end{subfigure}
  \caption{Rank-based residual encoding. Green boxes show the quantization intervals of scaled base weights. (a) Scalar schemes require residual bits only for intervals crossing a cell boundary. (b) Lattice schemes rank nearby codebook entries by distance. In both cases, \sys encodes the rank of the correct code rather than its value. The lattice is illustrated in 2-D.}
  \label{fig:codec}
\end{figure}

\sys achieves a much more compact residual by exploiting both where mismatches can occur and which target codes are possible. Mismatches arise from the rounding error introduced when quantizing the full-precision weights into the base variant. Because the base variant uses a high-precision scheme such as Q8\_0, this error is small. Each base weight confines the original weight to a narrow \emph{quantization interval}, shown as the green box in Figure~\ref{fig:codec}. This interval not only identifies where rounding may produce a mismatch but also narrows down the possible target codes.

Since the delta encoder and reconstruction worker share the same base weights and retained scales, both can identify the same potential mismatch locations and rank candidate codes by their distance. Rather than storing the location and value of each mismatch, \sys stores only the rank of the correct code at each potential mismatch location. Because the correct code is typically among the nearest candidates, its rank requires only a few bits. We describe how this \emph{rank-based encoding} works for scalar and lattice schemes below.

\paragraph{Scalar schemes.}
For one-dimensional grids such as Q4\_K (Figure~\ref{fig:codec-scalar}), most weights require no residual bits. When a base weight’s quantization interval lies entirely within a target cell, rounding the base weight reproduces the original code. A mismatch is possible only when the interval crosses a cell boundary. Both the encoder and worker independently identify these intervals and rank the two candidate codes by distance, requiring only one bit to identify the correct code. On a 262\,k-weight Qwen3-8B Q4\_K tensor, only 3.6\% of weights have boundary-crossing intervals. This encoding requires 4.2\,bits per actual mismatch, compared with 12.8\,bits for \texttt{zstd}-compressed positioned patches.

\paragraph{Lattice schemes.}
For 4- or 8-weight tuples in vector codebooks such as IQ2\_XXS (Figure~\ref{fig:codec-lattice}), identifying boundary-crossing intervals is computationally expensive. Instead, both the encoder and worker rank codebook entries by their distance from each scaled base tuple and encode the original code’s rank. The base variant’s small rounding errors usually keep the original code among the nearest candidates. Across lattice schemes, the nearest entry (rank 0) reproduces 78–91\% of original codes; the four nearest (ranks 0–3) cover 98–99.7\%, allowing compact rank encoding.

\subsubsection{Chunked Reconstruction}
\label{sec:design:chunks}

\begin{figure}[t]
  \centering
  \begin{subfigure}[t]{0.5\columnwidth}\centering
    \includegraphics[width=\linewidth]{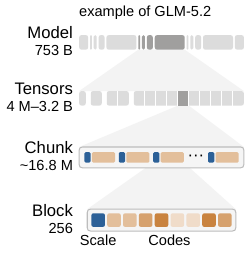}
    \caption{Weight chunks}\label{fig:chunks}
  \end{subfigure}%
  \begin{subfigure}[t]{0.5\columnwidth}\centering
    \includegraphics[width=\linewidth]{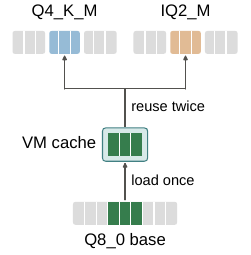}
    \caption{Cross-variant cache reuse}\label{fig:plan}
  \end{subfigure}
  \caption{Weight-aligned chunking enables parallel streaming and
  cross-variant cache reuse.}
  \label{fig:chunks-slices}
\end{figure}

Once scales are fixed, weight blocks can be reconstructed independently.
Individual GGUF blocks, however, hold only 32--256 weights, or roughly
50--210\,B. They are too small to index, fetch, or schedule one by one. Whole
tensors are too coarse: a single tensor can span several gigabytes. \sys
therefore groups blocks from the start of each tensor into self-contained
\emph{weight chunks} of up to $2^{24}$ weights. Figure~\ref{fig:chunks} depicts the
layout. A chunk is the unit of random access and parallelism: one worker
thread reconstructs its blocks sequentially, while cores process different
chunks concurrently.

Partitioning tensors into weight-aligned chunks brings three benefits. First, reconstruction can stream output in file order and release each chunk’s inputs immediately. Worker memory is thus bounded by the number of in-flight chunks rather than model size. Second, a range request reconstructs only the chunks that overlap its byte range. Third, because chunk boundaries align at the same weight indices across variants, corresponding slices of sibling variants access largely the same base chunks. This overlap, shown in Figure~\ref{fig:plan}, lets the coordinator colocate related slices on the same VM and reuse cached base chunks across variants (\S\ref{sec:design:cache}).

\subsubsection{Byte-Exact Reconstruction}
\label{sec:design:exact}

Reconstructed file must match its original byte for byte.  \sys ensures this through two safeguards.

First, encoding and reconstruction must identify the same boundary-crossing intervals and rank candidate codes identically. Floating-point differences across CPUs or compilers can change these decisions, causing residual bits to become misaligned. \sys prevents such drift through fixed operation order, standard IEEE rounding, and deterministic tie-breaking, including for zero or subnormal scales.

Second, the residual must capture all outlier codes. Importance-weighted quantization may select non-adjacent scalar codes or distant lattice entries, which \sys records as explicit escapes. Headers and unquantized tensors are stored directly in the delta.

\subsection{On-Demand Delivery}
\label{sec:design:stream}

On a download request, the coordinator chooses among the three paths in
Figure~\ref{fig:overview}. Full files on path 1 and cached variants on
path 3 stream straight from object storage. Uncached deltas
on path 2 are partitioned across reconstruction VMs. Workers reconstruct and
stream the target variant on the fly, optionally admitting it to the variant
cache.

\subsubsection{Parallel Reconstruction}
\label{sec:design:parallel}

No single economical VM shape fits every variant. Fast scalar reconstruction
hits per-VM network egress caps long before filling CPUs, whereas compute-heavy
lattice schemes saturate vCPUs well below line rate. To decouple client
throughput from single-VM limits, the coordinator splits each uncached request
into contiguous \emph{delivery slices} along weight-chunk boundaries.
Each slice streams at the same share of the
target rate, so the coordinator balances slices by bytes. 
The coordinator also sizes the
slice count to VM capacity and returns the assigned VM endpoints to the client.

Each reconstruction worker fetches only its slice's base and delta byte ranges.
Worker threads reconstruct chunks into bounded buffers and pace output in file
order at the slice's share of the 10\,Gbps target rate. Meanwhile, the client
writes slices concurrently to their file offsets and verifies chunk digests.
Because fetching, reconstruction, and network transmission are pipelined across
chunks, the first bytes leave a VM as soon as its first chunk finishes. This
keeps time-to-first-byte low without buffering whole files or slices in memory.

\subsubsection{Two-Level Caching}
\label{sec:design:cache}

\sys uses two caches for complementary locality.

\paragraph{Shared variant cache.}
A storage-backed variant cache captures \emph{same-variant} locality: it holds
completed GGUF files so popular variants stream directly without compute.
Reconstruction CPU per byte varies by over an order of magnitude between scalar
and lattice schemes. \sys therefore evicts files using cost-aware
GreedyDual-Size with Frequency, or GDSF~\cite{cherkasova1998gdsf}. This policy weights each file by both access
frequency and reconstruction cost per byte. Small, CPU-heavy lattice variants
stay cached ahead of large, cheap-to-reconstruct scalar files.

\paragraph{Per-VM base-chunk cache.}
Each reconstruction VM also caches recently read base chunks to
capture \emph{cross-variant} locality. Downloads that miss in the variant
cache---such as requests for different quantization schemes of the same
model---can still share the group's base variant. Because weight chunks align by
weight index, slice~$i$ of sibling variants reads largely the same base chunks.
The coordinator exploits the overlap illustrated in Figure~\ref{fig:plan} using
rendezvous hashing on the base variant ID and slice index, considering only VMs
with enough free reconstruction CPU and egress headroom. Related slices share a VM when capacity permits, turning cold variant misses
into warm hits without overloading it.

\subsubsection{Failure Recovery and Client Compatibility}
\label{sec:design:failures}

Independent weight chunks make mid-download recovery simple and stateless. If a
slice connection closes early or stalls past a timeout, the client keeps all
verified chunks and asks the coordinator to reassign only the remaining chunks
of that slice. A new VM resumes from that chunk boundary, and the client writes
at the original file offsets while other slices continue uninterrupted.

For an uncached variant, the coordinator returns a URL and file offset for each slice. Our client fetches slices concurrently from reconstruction VMs and writes them at their assigned offsets. Single-connection clients such as \texttt{curl} request one whole-file slice and receive a standard HTTP response at the lower single-slice rate. The Hub’s Xet downloader also fetches data concurrently but requires a protocol adapter to use our slice URLs~\cite{hf-xet-download}.

%% file: sections/evaluation.tex
\section{Evaluation}
\label{sec:eval}

We evaluate whether \sys's trade-off between storage at rest and on-demand
reconstruction pays off in both live performance and total Hub efficiency.
Specifically, \sys must shrink multi-variant storage without slowing downloads,
preserve every file byte for byte, and keep reconstruction compute cheaper than
the storage it replaces. To test these goals across realistic scales, we combine
a 9.6\,TB benchmark corpus, a 17-VM cloud prototype, and a trace-driven model of
the Hub.

\begin{figure*}[t]
  \centering
  \begin{subfigure}[t]{0.25\textwidth}\centering
    \includegraphics{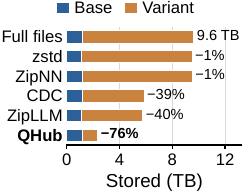}
    \caption{Storage by method}\label{fig:eval-storage}
  \end{subfigure}%
  \begin{subfigure}[t]{0.25\textwidth}\centering
    \includegraphics[trim=0 0 252 0,clip]{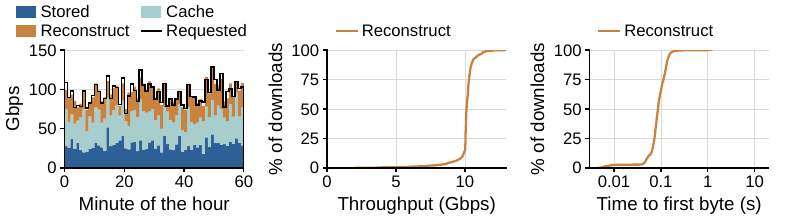}
    \caption{Delivered load}\label{fig:eval-load}
  \end{subfigure}%
  \begin{subfigure}[t]{0.25\textwidth}\centering
    \includegraphics[trim=126 0 126 0,clip]{fig-sys-replay.pdf}
    \caption{Throughput}\label{fig:eval-rate}
  \end{subfigure}%
  \begin{subfigure}[t]{0.25\textwidth}\centering
    \includegraphics[trim=252 0 0 0,clip]{fig-sys-replay.pdf}
    \caption{First-byte latency}\label{fig:sys-latency}
  \end{subfigure}
  \caption{End-to-end storage and delivery performance. Corpus storage drops by
  76\%. In the one-hour replay, delivery keeps pace with requested load,
  reconstructed downloads sustain about 10\,Gbps, and 99\% start within 0.2\,s.}
  \label{fig:eval-overview}
\end{figure*}

After outlining our methodology in \S\ref{sec:eval:method}, we present the
results top down. \S\ref{sec:eval:e2e} measures end-to-end storage savings and
live download performance, summarized in Figure~\ref{fig:eval-overview}.
\S\ref{sec:eval:cost} then projects monthly cost and annual carbon across all
Hub quantized model storage and validates the model against prototype runs. Next,
we take a closer look at the two mechanisms behind these results.
\S\ref{sec:eval:codec} examines delta compactness, single-core reconstruction
speed, and byte-exact fidelity. \S\ref{sec:eval:delivery} evaluates parallel
scaling, streaming memory bounds, and range requests. Finally,
\S\ref{sec:eval:ablation} studies archival tiering and key design choices.

\subsection{Methodology}
\label{sec:eval:method}

\paragraph{Datasets and workloads.}
Our September 1, 2026 Hub snapshot contains 17.8\,PB in 1.9\,M GGUF files and
daily repository download counts through August 31~\cite{hf-hub-stats}.
For the Hub-wide cost model, we replay three months of download counts (June 1--
August 31, 2026). To estimate per-file
arrivals, we distribute each repository's downloads across variants and
time. We model 4-bit variants as the most popular, following
community recommendations for balancing model size and quality. Variant
popularity halves with each step away from 4 bits. To capture daily
fluctuations in demand, we model a sinusoidal daily cycle with a peak of
1.5$\times$ and a trough of 0.5$\times$ the mean.

Hub counts include HEAD and ranged requests~\cite{hf-download-stats}. We treat
every count as a full-file download. This produces 3.9\,EB/month of modeled
GGUF traffic, above the 1\,EB/month reported for the entire
Hub~\cite{chaumond2026cdn}. The model thus overestimates reconstruction work.

We construct two datasets to match our evaluation goals. Most Hub variants are
cold and receive no downloads on a given day. To test live delivery under
active demand, our \emph{prototype workload} samples 80 variant groups from the
1,000 most requested groups. Together they represent 0.5\% of daily Hub GGUF
download bytes, replayed over one peak hour at a mean load of 95.0\,Gbps.

Popular groups, however, may not reflect the storage mix of the full Hub. To
estimate Hub-wide storage savings, we build a separate \emph{benchmark corpus}
by randomly sampling models across size strata. This 9.6\,TB corpus spans 478
variants of 31 models from 0.5B to 268B parameters. We apply
inverse-probability weights to estimate byte-weighted Hub averages.
Table~\ref{tab:datasets} summarizes both datasets.

\begin{table}[t]
  \centering
  \small
  \caption{Benchmark corpus and one-hour prototype workload, which replays
  0.5\% of Hub GGUF traffic. }
  \label{tab:datasets}
  \begin{tabular}{@{}lrr@{}}
    \toprule
    & Benchmark corpus & Prototype workload \\
    \midrule
    Model groups & 31 & 80 \\
    Files & 509 & 494 \\
    Storage footprint & 9.6\,TB & 3.0\,TB \\
    \midrule
    Requests & -- & 10,812 \\
    Bytes requested & -- & 42.7\,TB \\
    Mean load & -- & 95.0\,Gbps \\
    \bottomrule
  \end{tabular}
\end{table}

\paragraph{Baselines.}
We compare \sys with full storage and archival tiering. Lossless compression
baselines are level~3 \texttt{zstd} and ZipNN~\cite{hershcovitch2025zipnn} with
float32 grouping. Deduplication baselines are content-defined chunking~\cite{lbfs,xia2016fastcdc} with 64\,KiB average
chunks and ZipLLM~\cite{wang2026zipllm}. We also
test on-demand requantization from 16-bit weights using
\texttt{llama-quantize}, measured by scheme on Qwen3-8B.

\begin{table}[t]
  \centering
  \small
  \setlength{\tabcolsep}{3.5pt}
  \caption{Cost and carbon model inputs for Google Cloud \texttt{us-east1}.}
  \label{tab:params}
  \begin{tabular}{@{}p{0.28\columnwidth}p{0.65\columnwidth}@{}}
    \toprule
    Input & Assumption \\
    \midrule
    Storage & GCS Standard: 0.02\,USD/GiB-month \\
    Scalar VM & \texttt{c4d-standard-4}: 4 vCPU, 0.187\,USD/h \\
    Lattice VM & \texttt{c4d-highcpu-8}: 8 vCPU, 0.318\,USD/h \\
    VM network & 6.7\,Gbps external; 20\,Gbps total \\
    \midrule
    Facility & PUE 1.09~\cite{google-pue}; grid 576\,gCO$_2$e/kWh~\cite{google-region-carbon} \\
    HDD drives & 1.77\,kgCO$_2$e/TB embodied; 0.21\,W/TB~\cite{seagate-exos32-lca} \\
    HDD racks & $1/0.41$ rack scaling~\cite{mcallister2024storage}; 1.5$\times$ replication \\
    Compute VMs & GreenSKU server share~\cite{wang2024greensku}; 0.44 power derating \\
    Lifetime & 6\,yr~\cite{wang2024greensku} \\
    \bottomrule
  \end{tabular}
\end{table}

\paragraph{Prototype implementation.}
\sys comprises roughly 5,800 lines of C, Python, and Go. The delta encoder and
reconstruction kernels use 1,300 lines of C and 1,000 lines of Python. The C
kernels use AVX-512 intrinsics on x86 and operate directly on \texttt{ggml}
block layouts without linking \texttt{llama.cpp}. We compile them with
\texttt{-ffp-contract=off} and \texttt{-fno-fast-math} under default IEEE
rounding to preserve byte-exact reconstruction across CPUs. The cloud delivery
runtime uses 2,800 lines of Python for the SQLite-backed coordinator,
reconstruction worker, and upload pipeline, paired with a 660-line Go fetcher
for parallel HTTP/1.1 range reads from Cloud Storage. We used Claude Code to
assist with coding and testing, while the system design, delta format, and
experiments are our own.

\paragraph{Hardware and metrics.}
The cloud prototype runs on Google Cloud Storage and 17 AMD Turin C4D VMs in
\texttt{us-east1}. Each uncached file streams across six parallel slices at a
10\,Gbps aggregate target rate, matching a 10\,GbE client link. For comparison,
\texttt{hf download} on our 10\,GbE server fetched 8\,GB GGUF files at
0.7--2.2\,Gbps and peaked at 3.5\,Gbps in high-performance mode. Our 10\,Gbps
target thus leaves ample headroom above typical client download speeds.

Single-core benchmarks run on an Intel Xeon 6787P. Table~\ref{tab:params} lists
cloud prices and lifecycle carbon factors. Across experiments, we report storage
footprint, delivery throughput, first-byte latency, and Hub-wide cost and carbon
emissions. Cost excludes identical client egress across systems.

\subsection{End-to-End Performance}
\label{sec:eval:e2e}

We begin with headline system performance, asking whether \sys shrinks
multi-variant storage while serving live downloads at line rate.
Figure~\ref{fig:eval-overview} summarizes both sides.

\begin{figure}[t]
  \centering
  \begin{subfigure}[t]{0.5\columnwidth}\centering
    \includegraphics[width=\linewidth]{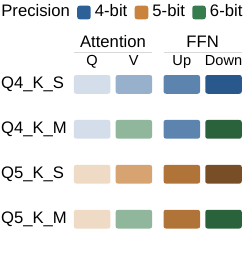}
    \caption{Tensor sharing across schemes}\label{fig:dedup-mix}
  \end{subfigure}%
  \begin{subfigure}[t]{0.5\columnwidth}\centering
    \includegraphics[width=\linewidth]{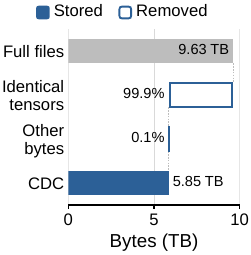}
    \caption{Chunk deduplication savings}\label{fig:dedup-removed}
  \end{subfigure}
  \caption{Chunk deduplication saves bytes because there are shared tensors across different schemes. Same color represent same tensor.}
  \label{fig:dedup-sources}
\end{figure}

\paragraph{Corpus storage.}
Figure~\ref{fig:eval-storage} reports little storage savings from lossless
compression on the 9.6\,TB corpus: packed low-bit codes have high byte entropy. Chunk
deduplication and ZipLLM remove 39--40\% of bytes, almost entirely from
identical tensors shared across variants of the same model. A quantization
recipe such as Q4\_K\_M assigns a scheme to each tensor. When two recipes assign
the same scheme to a tensor, they store identical bytes for it.
Figure~\ref{fig:dedup-mix} breaks down this tensor sharing.
Figure~\ref{fig:dedup-removed} attributes 99.9\% of bytes removed by chunk
deduplication to identical tensors; 98.2\% are shared among variants of one model. Cross-precision
differences still leave over half the corpus stored. \sys shrinks the 9.6\,TB
corpus to 2.3\,TB, a 4.1$\times$ reduction. Shared bases dominate; derived variants become compact deltas.

\paragraph{Download throughput and latency.}
These storage savings carry no delivery penalty in our cloud prototype. During
the one-hour replay, \sys reconstructs 28\% of requested bytes on demand and
serves the rest from stored bases, full files, or the variant cache.
Figure~\ref{fig:eval-load} plots delivered throughput against requested load;
the two track closely throughout the hour. Reconstructed downloads sustain
10.1\,Gbps at
the median and 9.8\,Gbps at p10 in Figure~\ref{fig:eval-rate}, matching direct
Cloud Storage reads. Across all downloads, both the median and p10 reach
10.0\,Gbps, while compute-heavy lattice variants still reach 8.7\,Gbps at p10.

Streaming each chunk as soon as it finishes also provides low startup delay. Figure~\ref{fig:sys-latency} reports median
first-byte latencies of 0.09\,s for reconstructed files, matching 0.13\,s
for direct Cloud Storage reads.
All audited 1,160 downloads
matched their SHA-256 digests across Intel Xeon encoders and AMD Turin VMs.

\subsection{Hub-Wide Cost and Carbon Savings}
\label{sec:eval:prototype}
\label{sec:eval:cost}

Serving compact deltas at line rate trades stored bytes for reconstruction VMs
and a small variant cache. We next evaluate whether this trade-off reduces
monthly dollar cost and annual carbon emissions across the full Hub.

\paragraph{Hub-wide cost model.}
We model monthly Hub cost as the sum of three components, using the prices in
Table~\ref{tab:params}:
{\setlength{\leftmargini}{1.2em}
\begin{itemize}\setlength{\itemsep}{2pt}\setlength{\parskip}{0pt}\setlength{\parsep}{0pt}
\item \textbf{Storage.} We estimate object storage from the size and
quantization scheme of each file in the Hub snapshot. Non-GGUF files count at
their full sizes under every method. For GGUF files, we form variant groups as
in \S\ref{sec:design:base-variants}, store one full base per group, and scale
each derived file by its scheme's measured stored share from the benchmark
corpus. Files without a usable base or supported encoding fall back to full
storage. For \sys, stored objects occupy 4.6\,PB of the 17.8\,PB GGUF snapshot
and cost 86\,k USD/month.

\item \textbf{Cache.} We provision the shared variant cache in Standard storage
at 3\% of the original GGUF bytes, adding 10\,k USD/month.

\item \textbf{Compute.} We size the scalar and lattice VM pools independently so
each pool meets its hourly peak demand for CPU and network egress:
\[
N = \max\Bigl(\frac{V}{v},\ \frac{C}{E_{\mathrm{client}}},\
  \frac{C+W}{E_{\mathrm{total}}}\Bigr).
\]
Here $N$ is the number of VMs, $V$ is busy vCPUs, $C$ is client traffic, $W$ is
cache-write traffic, and the denominators are per-VM limits.
$E_{\mathrm{client}}$ caps client-facing egress, while $E_{\mathrm{total}}$ caps
combined client and cache-write egress. On C4D VMs, we measured 6.7\,Gbps to
an external IP and 19.1\,Gbps to an internal IP, setting these respective
caps~\cite{gcp-c4d}. Client egress bounds the scalar pool, while
reconstruction CPU bounds the lattice pool. Together, the two pools cost
28\,k USD/month.
\end{itemize}}

\paragraph{Monthly cost against baselines.}
\sys cuts monthly Hub GGUF cost by 63\%, from 331\,k to 124\,k USD.
ZipNN saves 9\%, mostly by storing identical files once. Chunk deduplication
and ZipLLM save 40--41\%, and Xet saves 22\%.

On-demand requantization costs 339\,k USD/month. Missing source weights,
missing calibration data, and unsupported schemes force it to store 39\% of
bytes in full. Even with
30\% of bytes cached, requantization's scale search needs 4.4$\times$ as many
peak vCPUs as \sys with its 3\% cache.

Figure~\ref{fig:teaser} extends the comparison to all quantized
formats, where \sys saves 54\%.

\begin{figure}[t]
  \centering
  \includegraphics[width=\columnwidth]{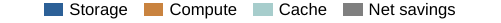}\par
  \begin{subfigure}[t]{0.56\columnwidth}\centering
    \includegraphics[width=\linewidth]{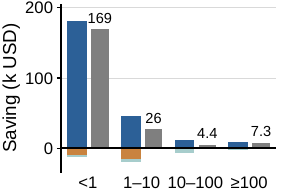}
    \caption{By downloads per day}\label{fig:advantage-frequency}
  \end{subfigure}%
  \begin{subfigure}[t]{0.44\columnwidth}\centering
    \includegraphics[width=\linewidth]{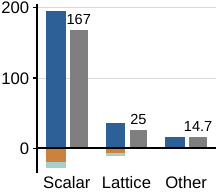}
    \caption{By quantization family}\label{fig:advantage-kind}
  \end{subfigure}
  \caption{Cold files and scalar schemes drive most of \sys's net savings. \emph{Other}
  covers 16-bit files and rare schemes.}
  \label{fig:advantage-split}
\end{figure}

\paragraph{Where savings come from.}

Cold variants drive most of these net savings. Files downloaded less than once a
day represent 75\% of GGUF bytes yet only 6\% of downloads, contributing
169\,k USD/month in net savings. Even so, every popularity tier achieves net
savings in Figure~\ref{fig:advantage-split}. Across quantization families,
scalar schemes save the most because they occupy more storage and take less CPU
to reconstruct.

\begin{figure}[t]
  \centering
  \begin{subfigure}[t]{0.5\columnwidth}\centering
    \includegraphics[width=\linewidth]{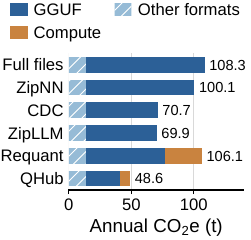}
    \caption{us-east1 grid}\label{fig:carbon-methods}
  \end{subfigure}%
  \begin{subfigure}[t]{0.5\columnwidth}\centering
    \includegraphics[width=\linewidth]{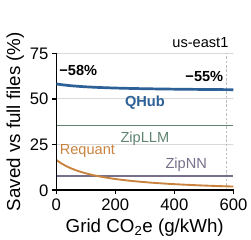}
    \caption{Across grids}\label{fig:carbon-grid}
  \end{subfigure}
  \caption{\sys cuts the annual carbon emissions of the Hub's quantized models
  by 55\% on us-east1's grid and by 58\% on carbon-free power. All methods
  store non-GGUF formats in full.}
  \label{fig:carbon}
\end{figure}

\paragraph{Carbon emissions.}
Replacing storage capacity with on-demand compute raises a parallel question for
environmental impact. We therefore model annual lifecycle emissions across both
storage and VMs. For storage, we convert modeled bytes, including the cache,
into replicated HDD capacity and scale drive power and manufacturing emissions
to full racks. We amortize manufacturing emissions over six years and compute
operational emissions from facility PUE and grid carbon intensity. We apply the
same lifecycle accounting to the VM pools using the power derating in
Table~\ref{tab:params}.

Figure~\ref{fig:carbon} quantifies the lifecycle effect. \sys cuts annual
emissions across all quantized models by 55\%, from 108 to 49\,t\,CO$_2$e/year.
For GGUF alone, the reduction is 63\%, from 94 to 34\,t. The storage emissions avoided far outweigh the
compute emissions added by reconstruction. Figure~\ref{fig:carbon-grid}
varies grid intensity and disk replication from 1.33 to 3$\times$; savings
remain between 54\% and 60\%. Requantization, by contrast, depends heavily
on grid intensity because electricity dominates its compute footprint. Its
carbon savings fall from 17\% with carbon-free power to 2\% on the
\texttt{us-east1} grid.

\begin{table}[t]
  \centering
  \small
  \setlength{\tabcolsep}{4pt}
  \caption{Cost-model predictions match real world results. Error is the
  prototype's difference from the model, relative to the model. }
  \label{tab:validation}
  \begin{tabular}{@{}lrrr@{}}
    \toprule
    Workload & Prototype & Model & Error \\
    \midrule
    \multicolumn{4}{@{}l}{\emph{Storage (\$/month)}} \\
    \quad Replay & 34.2 & 32.0 & $+$6.9\% \\
    \midrule
    \multicolumn{4}{@{}l}{\emph{Delivery (\$/hour)}} \\
    \quad Replay & 0.77 & 0.78 & $-$1.3\% \\
    \quad 2$\times$ load & 1.53 & 1.56 & $-$1.9\% \\
    \quad 3$\times$ load & 2.24 & 2.33 & $-$3.9\% \\
    \bottomrule
  \end{tabular}
\end{table}

\paragraph{Cost-model validation.}
To check the accuracy of our Hub-wide model, Table~\ref{tab:validation} compares
its predictions against cloud prototype runs at identical list prices. Modeled
delivery cost agrees within 4\% across the baseline replay and stress runs at
2$\times$ and 3$\times$ load. Prototype storage costs 7\% more than modeled
because noisy lineage metadata in popular groups triggers encoding fallbacks, which store the full file.

\subsection{Compact Storage and Fast Reconstruction}
\label{sec:eval:codec}

The end-to-end and Hub-wide gains above rest on two technical pillars: deltas
that are both compact and fast to reconstruct, and a runtime that streams chunks
in parallel. We examine the delta representation first on the benchmark
corpus, measuring stored footprint, single-core speed, and byte-exact fidelity.

\begin{figure}[t]
  \centering
  \includegraphics[width=\columnwidth]{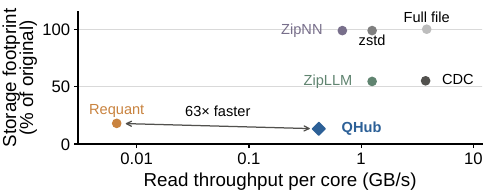}
  \caption{\sys dominates baselines in Hub-weighted storage and single-core
  read throughput, storing less than requantization while reconstructing
  variants 63$\times$ faster.}
  \label{fig:methods}
\end{figure}

\paragraph{Storage and single-core speed.}
Weighted to the Hub, \sys stores 13.2\% of derived variant bytes and
reconstructs them at 0.42\,GB/s per core. K-quants reach a 12.5\% stored share
at 1.27\,GB/s per core. Lattice schemes reach 17.3\% at 0.09\,GB/s.

Figure~\ref{fig:methods} compares baselines. Lossless compression retains about
99\% of bytes, and chunk deduplication and ZipLLM retain about 55\%.
Requantization retains 18\% after counting unsupported variants, yet read-path
scale search limits its speed to 6.6\,MB/s per core. \sys stores less than
requantization and reconstructs variants 63$\times$ faster.

\begin{figure}[t]
  \centering
  \includegraphics[width=\columnwidth]{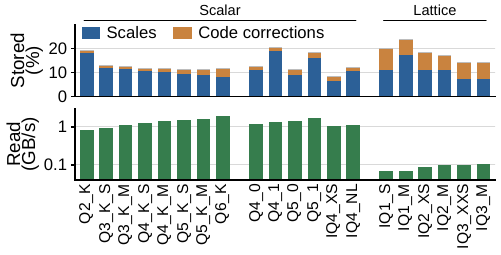}
  \caption{Retained scales dominate delta size across quantization schemes,
  while single-core reconstruction throughput tracks bit width and family.}
  \label{fig:types}
\end{figure}

\paragraph{Quantization schemes and model size.}
Figure~\ref{fig:types} breaks results down by scheme. Retained scales dominate
scalar delta size, while lattice deltas also carry codebook-rank residuals.
Narrower schemes pack more weights per gigabyte, so they reconstruct more
slowly. Throughput spans 1.9\,GB/s on Q6\_K to 0.1\,GB/s on IQ1--3.

Stored share changes little with model size. Between models below 10B and above
35B parameters, the median shifts by under one percentage point for scalar
schemes and three for lattice schemes. We use these rates Hub-wide.

\begin{figure}[t]
  \centering
  \includegraphics[width=\columnwidth]{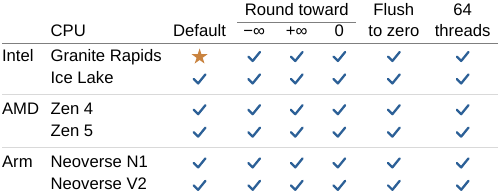}
  \caption{Byte-exact reconstruction across x86 and Arm CPUs, floating-point
  modes, and thread counts on stress-test files. The star marks the
  reference configuration.}
  \label{fig:exactness}
\end{figure}

\paragraph{Byte-exact reconstruction.}
Speed and compactness cannot come at the expense of file integrity. We ran a
stress test spanning every supported quantization scheme across Intel, AMD, and
Arm CPUs. It produced identical deltas and reproduced every file byte for byte.
The cross-platform matrix in Figure~\ref{fig:exactness} confirms exact
agreement across six CPUs, floating-point modes, and thread counts.

\subsection{Parallel Streaming Delivery}
\label{sec:eval:delivery}

Single-core reconstruction averages 0.42\,GB/s, so meeting a 10\,Gbps download
target requires scaling across cores without inflating memory. We next evaluate
how weight-aligned chunking enables parallel reconstruction, bounded streaming
memory, and efficient range requests.

\begin{figure}[t]
  \centering
  \includegraphics[width=\columnwidth]{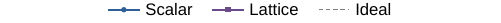}\par
  \begin{subfigure}[t]{0.5\columnwidth}\centering
    \includegraphics[width=\linewidth]{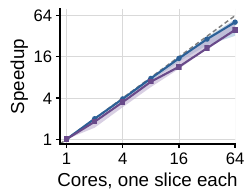}
    \caption{One file on many cores}\label{fig:decode-strong}
  \end{subfigure}%
  \begin{subfigure}[t]{0.5\columnwidth}\centering
    \includegraphics[width=\linewidth]{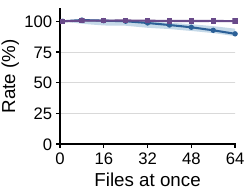}
    \caption{Many files at once}\label{fig:decode-shared}
  \end{subfigure}
  \caption{Reconstruction scales within and across files. (a) Near-linear speedup across CPU cores. (b) Concurrent file reconstructions maintain near-single-file throughput. Lines show medians over models ranging from 3B to 123B; shaded bands show the range.}
  \label{fig:decode-parallel}
\end{figure}

\paragraph{Parallel reconstruction.}
Independent weight chunks allow parallelism both within a single download and
across concurrent downloads. Figure~\ref{fig:decode-parallel} measures both.
Within one file, reconstruction scales nearly linearly to 64 cores, reaching
51--57$\times$ speedup on large scalar variants and 37--56$\times$ on lattice
variants. Across 64 concurrent files, scalar variants retain 88--94\% of their
single-core throughput, while lattice variants show almost no slowdown. Scalar
schemes perform little arithmetic per byte and therefore contend on memory
bandwidth, whereas lattice schemes remain compute-bound.

\begin{figure}[t]
  \centering
  \begin{subfigure}[t]{0.5\columnwidth}\centering
    \includegraphics[width=\linewidth]{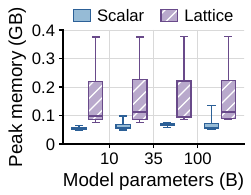}
    \caption{Streaming memory}\label{fig:file-memory}
  \end{subfigure}%
  \begin{subfigure}[t]{0.5\columnwidth}\centering
    \includegraphics[width=\linewidth]{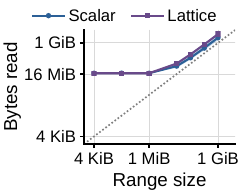}
    \caption{Range requests}\label{fig:ranged}
  \end{subfigure}
  \caption{Chunking enables memory-efficient streaming and range requests.}
  \label{fig:memory-ranged}
\end{figure}

\paragraph{Streaming memory and range requests.}
Streaming one chunk at a time bounds worker memory regardless of model size.
The measurements in Figure~\ref{fig:file-memory} put peak memory below
0.38\,GB per core across models from 0.5B to 268B parameters. A \texttt{c4d-standard-4} VM uses
at most 6.0\,GB, compared with 33--52\,GB when buffering whole slices.

Chunking also supports efficient HTTP range requests by reconstructing only the
overlapping chunks. Small ranges read at least one 18\,MiB chunk, while larger
ranges quickly approach whole-file I/O efficiency in Figure~\ref{fig:ranged}.

\subsection{Ablation Studies}
\label{sec:eval:ablation}

Finally, we isolate key design alternatives behind \sys. We test whether cloud
archival tiering can match \sys on cold files and evaluate variant-cache sizing
and eviction.

\begin{figure}[t]
  \centering
  \begin{subfigure}[t]{0.5\columnwidth}\centering
    \includegraphics[width=\linewidth]{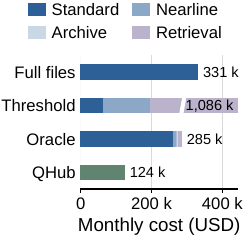}
    \caption{Different tiering policies}\label{fig:tiering-fees}
  \end{subfigure}%
  \begin{subfigure}[t]{0.5\columnwidth}\centering
    \includegraphics[width=\linewidth]{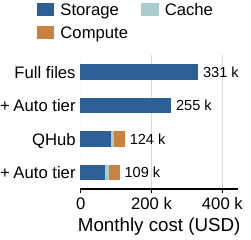}
    \caption{Enable auto tier}\label{fig:tiering-auto}
  \end{subfigure}
  \caption{(a) Tiering does not reach \sys's cost. Retrieval fees
  limit cost savings. (b) Auto tier pays no retrieval fees,
  and as an orthogonal optimization it also lowers \sys's cost.}
  \label{fig:tiering}
\end{figure}

\paragraph{Archival tiering.}
Because most GGUF files are cold, a natural alternative to \sys is placing them
in cheaper archival storage classes. Colder Cloud Storage classes cut storage
prices by 50--94\% relative to Standard, yet they charge 0.01--0.05\,USD per GB
read. We compare three tiering policies. \emph{Threshold} places files accessed
less than once per day in Nearline, a colder Cloud Storage class, and keeps the
rest in Standard. \emph{Oracle} uses future access knowledge to pick the
cheapest fixed class for each file. \emph{Auto tier} models Cloud Storage
Autoclass, which demotes untouched files after 30, 90, and 365 days and promotes
them back to Standard on read.

Even files downloaded less than once a day generate 95\,PB of monthly reads, causing Threshold’s retrieval fees to outweigh its storage savings. Although Oracle and Auto tier mitigate these fees, both leave most bytes in Standard, limiting their savings (Figure~\ref{fig:tiering-fees}). Besides, rather than replacing \sys, tiering actually complements it: combining \sys with Auto tier reduces costs by 57\% compared with tiering full files (Figure~\ref{fig:tiering-auto}).

\begin{figure}[t]
  \centering
  \begin{subfigure}[t]{0.5\columnwidth}\centering
    \includegraphics[width=\linewidth]{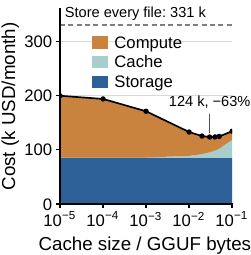}
    \caption{Cost by cache size}\label{fig:cache-hub}
  \end{subfigure}%
  \begin{subfigure}[t]{0.5\columnwidth}\centering
    \includegraphics[width=\linewidth]{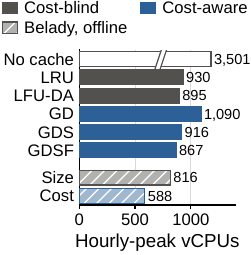}
    \caption{Peak vCPUs by policy}\label{fig:policy-cores}
  \end{subfigure}
  \caption{Hub-wide GGUF cost by variant-cache size and peak vCPUs by eviction policy.}
  \label{fig:cache}
\end{figure}

\paragraph{Cache size and eviction policy.}
Finally, Figure~\ref{fig:cache} evaluates sensitivity to the shared variant
cache. Monthly Hub cost changes by less than 1.5\% across a 2--4\% cache budget,
whereas shrinking the cache to 1\% raises total cost by 7\%. At our 3\% default,
cost-aware GDSF reduces peak vCPUs by up to 7\% relative to LRU, LFU-DA, and
size-only GDS by retaining small, CPU-heavy lattice variants.

%% file: sections/related.tex
\section{Related Work}
\label{sec:related}

\paragraph{LLM quantization.}
LLM.int8() and SmoothQuant use 8 bits, while GPTQ, AWQ, and SpQR quantize
weights to 3 or 4
bits~\cite{dettmers2022llmint8,smoothquant,gptq,awq,dettmers2024spqr}. QuIP,
QuIP\#, and AQLM reach 2 bits, the last two with lattice and additive codebooks
like GGUF's lattice
schemes~\cite{chee2023quip,tseng2024quipsharp,egiazarian2024aqlm,llama-quant}.
FP8, MXFP4, and NF4 add further number
formats~\cite{micikevicius2022fp8,rouhani2023microscaling,dettmers2023qlora}.
Because accuracy and speed trade off differently across
schemes~\cite{kurtic2025givemebf16}, publishers upload several encodings of
one model. Any-Precision LLM and Matryoshka Quantization nest lower-bit models
inside a higher-bit one~\cite{park2024anyprecision,nair2025matryoshka}, but
they define new formats and cannot reproduce files already on the Hub.

\paragraph{Deduplication and delta encoding.}
Exact-content sharing has a long history in ESX page sharing, LBFS, Venti,
Data Domain, and FastCDC~\cite{waldspurger02,lbfs,quinlan2002venti,zhu2008datadomain,xia2016fastcdc}.
Delta encoding and resemblance detection store a file as differences from a
similar file~\cite{tridgell1996rsync,korn2002vcdiff,douglis2003resemblance,shilane2012wan}.
Quantization grids and bit packing remove such byte matches across GGUF
variants. For model weights, ZipNN and DFloat11 losslessly compress
floating-point fields~\cite{hershcovitch2025zipnn,zhang2025dfloat11}. ZipLLM,
FM-Delta, ModelHub, and checkpoint systems store deltas between related models,
versions, or training
steps~\cite{wang2026zipllm,ning2024fmdelta,miao2017modelhub,eisenman2022checknrun,chen2020lccheckpoint,li2024excp},
all on floating-point weights. Like Lepton's byte-exact JPEG
recompression~\cite{horn2017lepton}, \sys 
codes each quantized variant against a base variant through retained scales
and a residual.

\paragraph{Trading storage for computation.}
Nectar recomputes rarely used derived datasets on demand, and Adams et al.\
model when this costs less than storage~\cite{gunda2010nectar,adams2009trading}.
Video CDNs transcode rarely watched segments only into requested bit
rates~\cite{krishnappa2015transcoding}. \sys applies this trade-off to model
hubs. Haystack, f4, and Pelican cut the cost of long-tail, warm, and cold
data~\cite{beaver2010haystack,muralidhar2014f4,balakrishnan2014pelican}, and
cloud archival tiers also charge for retrieval, as
\S\ref{sec:eval:ablation} shows. Unlike hit-ratio policies such as AdaptSize
and S3-FIFO~\cite{berger2017adaptsize,yang2023s3fifo}, the variant cache uses
cost-aware GDSF~\cite{cao1997costaware,cherkasova1998gdsf} with reconstruction
CPU as each file's cost.

\paragraph{Model hubs and serving.}
Hugging Face studies characterize model reuse and lineage, including quantized
derivatives~\cite{jiang2023ptmreuse,laufer2025anatomy,horwitz2025mother}, but
do not quantify storage redundancy across variants. ServerlessLLM, BlitzScale,
HydraServe, and Medusa cut weight-loading and cold-start
latency~\cite{fu2024serverlessllm,zhang2025blitzscale,lou2026hydraserve,zeng2025medusa}.
Tetris shares identical tensors in memory, and BitDelta, DeltaZip, and S-LoRA
serve many fine-tunes of one base
model~\cite{li2022tetris,liu2024bitdelta,yao2025deltazip,sheng2024slora}. \sys
targets the Hub's long tail of quantized files and serves unmodified GGUF files
to clients.

%% file: sections/conclusion.tex
\section{Conclusion}
\label{sec:conclusion}

Quantized variants dominate storage on model hubs, yet their cross-precision redundancy remains largely unexploited.
\sys stores one shared quantized base variant and represents each remaining variant with its original scales and a compact residual, enabling fast, byte-exact reconstruction without full-precision weights.
Weight-aligned chunking and caching enable parallel reconstruction and delivery at a median of 10\,Gbps.
Across the Hub, \sys reduces monthly costs by 63\% for GGUF and 54\% across all quantized models, while cutting annual carbon emissions by 55\%.
These results demonstrate that cross-precision delta storage can make model hubs more sustainable without compromising download performance.